\documentclass[10pt,a4paper]{article}

\usepackage[textwidth=30pc,textheight=46pc,centering]{geometry}

\usepackage[utf8]{inputenc}
\usepackage[T1]{fontenc}
\usepackage[british]{babel}
\usepackage{amsmath}
\usepackage{amssymb}
\usepackage{amsthm}
\usepackage{graphicx}
\usepackage{subcaption}
\usepackage{booktabs}
\usepackage{algorithm}
\usepackage{algpseudocode}
\usepackage{microtype}
\usepackage{xcolor}
\usepackage{url}

\usepackage[numbers,square,sort&compress]{natbib}

\usepackage{hyperref} % load last

\newcommand{\alttext}[1]{\par\vspace{3pt}{\footnotesize\raggedright\noindent\textit{Alt text:} #1\par}}

\theoremstyle{plain}
\newtheorem{theorem}{Theorem}[section]
\newtheorem{proposition}[theorem]{Proposition}

\theoremstyle{definition}
\newtheorem{definition}[theorem]{Definition}

\newtheorem{example}[theorem]{Example}
\theoremstyle{remark}
\newtheorem{remark}[theorem]{Remark}

\title{Network System Forecasting Despite Topology Perturbation}

\author{%
  Ramzi Dakhmouche\textsuperscript{1,2,*}, Ivan Lunati\textsuperscript{2}, and Hossein Gorji\textsuperscript{2}\\[1.5ex]
  {\small \textsuperscript{1}Institute of Mathematics, \'Ecole Polytechnique F\'ed\'erale de Lausanne, Lausanne, Switzerland}\\
  {\small \textsuperscript{2}Computational Engineering Lab, EMPA, D\"ubendorf, Switzerland}\\[1ex]
  {\small \textsuperscript{*}Corresponding author: \texttt{ramzi.dakhmouche@epfl.ch}}%
}
\date{}

\begin{document}

\maketitle

\begin{abstract}
Many real-world complex systems, such as epidemic, traffic, and logistics systems, are dynamical systems on networks: each node evolves under its own dynamics and interacts with its neighbours through a sparse topology. Forecasting the node states of large networks is computationally demanding, and it is further complicated by the fact that the topology is rarely known exactly, owing to partial observation, measurement noise, or structural disruptions. We study the predictability of dynamics on networks whose topology is subject to random perturbations, a problem of practical importance that has received limited attention. For dynamics supported on a low-dimensional subspace, as observed in many network models, we identify three regimes in the large-network limit, for both Bernoulli and Gaussian edge perturbations. When the perturbation level decays faster than $1/n$, where $n$ is the number of nodes, the perturbed trajectories converge in expectation to the unperturbed ones; at the critical scale of order $1/n$, with a constant set by the principal modes of the dynamics, the deviation remains bounded; above this scale, the deviation is bounded away from zero. Motivated by this analysis, we propose a forecasting scheme that selects a small set of representative nodes through a Bayesian coreset reduction of the network trajectories, evolves this reduced state in time, and maps it back to the full network. We show that the mean squared error of the node selection scales at most linearly with the variance of the topology noise. Numerical experiments on real traffic networks, and on Barab\'asi--Albert and social web networks, demonstrate that the scheme achieves competitive predictive accuracy while remaining robust under topology uncertainty, with substantial reductions in computational cost.
\end{abstract}


% =====================================================================
\section{Introduction}
% =====================================================================

Network structure is ubiquitous in real-world interconnected systems, making the robustness of network forecasting a topic of major importance. It spans applications ranging from epidemic spread prediction to logistics and traffic network forecasting, among many others. In each of these settings, accurate prediction of system evolution is critical, yet practical deployments inevitably operate under imperfect knowledge---whether due to incomplete observations, measurement noise, or unforeseen structural disruptions.

Yet, robustness studies have so far been restricted to static network tasks \citep{ni2024exploring, zugner2019certifiable, wang2021certified, li2024boosting, wang2024distributionally}, such as node classification, edge classification, or graph regression. Data-driven modelling of nonlinear network dynamical systems, in turn, has mostly focused on proposing time-varying graph neural network (GNN) architectures \citep{liu2024spatial, lan2022dstagnn, shao2022decoupled, yan2024review} for settings with given, noiseless topologies, besides signal recovery schemes \citep{sardellitti2021online, ceci2018small}. Robustness to topology uncertainty in the dynamic, forecasting regime has thus received comparatively little attention, leaving a critical gap between the idealized assumptions of existing methods and the realities of deployment.

Here, we consider the problem of forecasting network systems under misspecification of the topology in a high-dimensional setting, that is, for networks with a large number of nodes. Such noise or uncertainty may arise, for instance, from partial observability in social networks, abrupt changes such as road closures due to accidents, or equipment failure in electrical grids. These perturbations can significantly distort the learned graph signal representations and, consequently, degrade forecasting performance---an issue that becomes particularly acute at scale, where the number of potentially corrupted edges grows rapidly with the network size.

Addressing this problem entails designing a scheme that mitigates the sensitivity to topology perturbations by probabilistically estimating the main components governing the evolution of the system state, that is, a robust model reduction scheme. Rather than attempting to recover the true topology explicitly---an ill-posed inverse problem in general---we pursue a complementary strategy: compressing the graph-structured signal into a low-dimensional, perturbation-resilient representation that retains the information most predictive of future system states. Specifically, our contributions are as follows:
\begin{itemize}
    \item We characterize the fundamental limits of predictability for network dynamical systems under random topology perturbations, identifying the noise regimes in which reliable forecasting is possible and those in which it necessarily breaks down.
    \item We propose \emph{Network Coreset Forecasting} (NCF), a robust and scalable forecasting framework that leverages probabilistic model reduction to compress high-dimensional network dynamics into a compact, perturbation-resilient representation, which is then efficiently evolved in time for prediction.
    \item We validate the proposed approach on synthetic and real-world network datasets, demonstrating competitive predictive accuracy under topology uncertainty alongside substantial reductions in computational cost relative to state-of-the-art methods.
\end{itemize}

The rest of the paper is organized as follows. In Section~\ref{related}, we review related work and contrast it with the question we address. In Section~\ref{problem}, we introduce the problem setting, followed by the theoretical analysis of predictability under various noise regimes in Section~\ref{sec:thery-sensitivity}. In Section~\ref{sec:forecast}, we present the proposed forecasting method, followed by numerical comparisons against the state of the art in Section~\ref{sec:numerics-results}. Finally, we discuss limitations in Section~\ref{sec:limitations} and conclude in Section~\ref{conclusion}.

% =====================================================================
\section{Related work} \label{related}
% =====================================================================

\subsection{Time-varying graph neural networks}

To leverage the expressive power of GNNs \citep{kipf2017semi} for graph time series forecasting, several architectures have been proposed. Early approaches evolved graph-extracted features with recurrent neural networks (RNNs) \citep{manessi2020dynamic, seo2018structured} or used an RNN to evolve the weights of a graph convolutional network (GCN) \citep{pareja2020evolvegcn}. More recently, various adaptive attention-based mechanisms have been proposed for spatial or temporal modelling \citep{guo2021learning, yan2024review}. For instance, \citet{lan2022dstagnn} combine a multi-order Chebyshev polynomial GCN with an adaptive self-attention mechanism to leverage dynamic spatial correlations within multi-scale neighbourhoods, whereas \citet{shao2022decoupled} combine a self-attention layer with a gated recurrent unit (GRU) \citep{cho2014learning} to model the non-diffusive component in traffic forecasting. Several approaches employ ordinary differential equations (ODEs) for temporal modelling \citep{li2024predicting, huang2020learning, luo2023hope}, which offer a natural framework for handling irregularly sampled observations and learning latent continuous-time dynamics; we refer to \citet{yan2024review} for an extensive review. Another recent approach targeting long-range forecasting is based on state-space models \citep{rahmannode}. However, these approaches assume that the graph is given or lack scalability. In contrast, we propose a forecasting scheme designed to be robust to graph topology perturbation or misspecification.

\subsection{Robustness of graph neural networks}

For static tasks such as node or edge classification, the robustness of GNNs has been extensively studied \citep{zugner2019certifiable, wang2021certified, bojchevski2019certifiable, xia2024gnncert, yang2024distributed, geisler2021robustness}, mainly focusing on adversarial defences against node or edge attacks. \citet{entezari2020all} and \citet{wu2019adversarial} propose pre-processing techniques to overcome adversarial perturbations via low-rank approximation of the adjacency matrix or gradient averaging, while \citet{zhang2020gnnguard} propose a mechanism that assigns higher weights to edges connecting similar nodes. On the other hand, \citet{wang2021certified} and \citet{zugner2019certifiable} propose certifiable defences against bounded adversarial attacks, via convex relaxation of the robust optimization target or randomized smoothing. More recently, \citet{xia2024gnncert} proposed the first deterministic certified defence, leveraging a majority vote among sub-graphs defined via an unperturbed hash function. Most of these approaches are too conservative for non-adversarial noise and do not scale to time-varying graphs, given the exponential explosion in the number of sub-graphs to consider once a temporal component is introduced.

\subsection{Reduced-order modelling}

Model reduction of parametric evolution equations governing physical systems has been extensively studied \citep{benner2015survey}, given the high computational cost of full-scale resolution. Two main families of methods have emerged: model-based projections and data-driven surrogates. Model-based approaches that leverage the structure of the governing equations include Galerkin projections \citep{hesthaven2007nodal}, Krylov subspace methods \citep{liesen2013krylov}, and dynamic low-rank approximations \citep{kazashi2025dynamical, musharbash2020symplectic}; they rely on different schemes to identify the underlying low-dimensional manifold that captures most of the system variability. More recently, data-driven and deep learning-based approaches have shown competitive performance, most notably Dynamic Mode Decomposition \citep{schmid2022dynamic}, physics-informed neural networks \citep{cai2021physics}, and neural operator learning \citep{lu2021learning, lifourier}. Nonetheless, most work has been restricted to low-dimensional noiseless dynamical systems, whereas we consider noisy high-dimensional network systems.

% =====================================================================
\section{Problem formulation and preliminaries} \label{problem}
% =====================================================================

A large class of natural and social processes can be described as high-dimensional dynamical systems evolving over a network. Despite the diversity of the underlying processes, the dynamics share a common mathematical structure: each node evolves according to its own self-dynamics while interacting with its neighbours according to the network topology. Formally,
\begin{equation} \label{net-eq}
\frac{dx_i(t)}{dt} = f(x_i(t)) + \sum_{j=1}^n a_{ij}\, g(x_i(t), x_j(t)), \; i = 1, \dots, n,
\end{equation}
with node states $(x_1, \dots, x_n)$, where $f$ describes the self-dynamics of $x_i$, $g$ captures the interactions with its neighbours, and the non-negative weights of $A = (a_{ij})_{1 \leq i, j \leq n}$ encode the network topology. A large number of real-world dynamic networks can be modelled in this way, including epidemic \citep{gao2022autonomous}, traffic \citep{ding2019application}, and gene regulation \citep{aubin2020gene} networks, among many others \citep{prasse2022predicting}.

Assume that $f$ and $g$ are unknown, but trajectories of the system nodes $(x_1(t_j), \dots, x_n(t_j))_{j \leq m}$ are given for different initial conditions. The task we address is forecasting node states for unseen initial conditions, as well as for $t > t_m$ as long as $(x_1(t), \dots, x_n(t))$ is defined, under perturbation or misspecification of the network topology. We consider discrete random perturbations represented as a matrix $(\varepsilon_{ij})_{1 \leq i, j \leq n}$ of independent and identically distributed (i.i.d.)\ Bernoulli random variables with success parameter $p \in (0, 1)$.

While \eqref{net-eq} provides a general model for network dynamics, the critical question remains: \emph{to what extent can such systems be predicted when the underlying topology is perturbed?} This is an open problem of both theoretical and practical importance, as the robustness of forecasts directly depends on whether the dynamics remain predictable under noisy or uncertain topologies. In the next section, we establish distinct noise regimes that characterize when reliable forecasting is possible and when it inevitably breaks down.

\begin{definition}[Principal modes] \label{def:modes}
Let $x(t)\in\mathbb{R}^n$ be the node-state vector and let $t_1<\cdots<t_\ell$ be snapshot times. Define the snapshots $z_j := x(t_j)$ and collect them in the snapshot matrix $Z := [z_1,\dots,z_\ell]\in\mathbb{R}^{n\times \ell}$. For an integer $m\ll n$, a set of vectors $\{y_k\}_{k=1}^m\subset\mathbb{R}^n$ is called a set of \emph{principal modes of rank $m$} if it solves the best-approximation problem
\begin{equation}
\min_{\substack{y_1,\dots,y_m\in\mathbb{R}^n\\ y_i^\top y_j=\delta_{ij}}}
\frac{1}{\ell}\sum_{j=1}^{\ell}\Big\| z_j - \sum_{k=1}^{m} (y_k^\top z_j)\, y_k \Big\|_2^2.
\end{equation}
For $\varepsilon_{\mathrm{POD}}\in(0,1)$, we say the trajectory is \emph{approximately supported} on $\mathrm{span}\{y_1,\dots,y_m\}$ if the first $m$ modes capture a $(1-\varepsilon_{\mathrm{POD}})$ fraction of the snapshot energy,
\begin{equation}
\frac{\sum_{k=1}^{m}\sigma_k^2}{\sum_{k=1}^{\min(n,\ell)}\sigma_k^2} \ \ge\ 1-\varepsilon_{\mathrm{POD}},
\end{equation}
where $\sigma_1\ge\sigma_2\ge\cdots\ge 0$ are the singular values of $Z$, that is, the diagonal entries of $\Sigma$ in the singular value decomposition $Z = U\Sigma V^\top$.
\end{definition}

\begin{example}
To illustrate the approximate low-dimensional support assumption (Definition~\ref{def:modes}) on diverse nonlinear dynamics, we note that widely used models spanning epidemic spreading, synchronization, and neural population dynamics, such as the Susceptible-Infected-Susceptible (SIS), Kuramoto (KUR), and Wilson--Cowan (WC) systems, feature low-dimensional effective dynamics. That is, across these models, the proper orthogonal decomposition (POD) spectrum of the snapshot matrix decays rapidly \citep{prasse2022predicting}, and $m\ll n$ principal modes effectively capture the entire snapshot energy. We provide further examples from real-world network dynamics in Table~\ref{tab:pems_dimensions}, which reports the state and effective dimensions of the traffic datasets of \citet{guo2021learning}, collected by the Caltrans Performance Measurement System (PEMS), where the effective dimension is the smallest number of modes explaining more than $95\%$ of the dynamics energy. This supports modelling the trajectories as evolving in a low-dimensional subspace, which motivates the regime analysis in Section~\ref{sec:thery-sensitivity}.
\end{example}

\begin{table}[ht]
\centering
\caption{PEMS datasets with state (number of nodes) and effective dimensions.}
\label{tab:pems_dimensions}
\small
\setlength{\tabcolsep}{3pt}
\begin{tabular}{lcccc}
\toprule
 & PEMS03 & PEMS04 & PEMS07 & PEMS08 \\
\midrule
State dim. & 358 & 307 & 883 & 170 \\
Effective dim. & 9 & 19 & 21 & 12 \\
\bottomrule
\end{tabular}
\end{table}

% =====================================================================
\section{Forecasting sensitivity to noise} \label{sec:thery-sensitivity}
% =====================================================================

\subsection{Information-theoretic limits}

In this section, we investigate the predictability of networks with noisy topologies. In the limit of a large number of nodes, we identify distinct noise regimes. Under small noise, the system remains arbitrarily predictable. For moderate noise, predictability persists but with limited accuracy. As expected, higher levels of random perturbation render the system effectively unpredictable. More precisely, we present two results, for discrete and continuous perturbations respectively. Throughout, given spatial modes $y_1,\dots,y_m$, we write
\begin{equation}
\kappa := \Big(\max_{k \le m} \|y_k\|_\infty\Big)^{-1}.
\end{equation}

\begin{proposition}[Discrete noise] \label{prop:discrete}
Consider a binary adjacency matrix $A = (a_{ij})_{1 \leq i, j \leq n}$ and a noise matrix $\varepsilon = (\varepsilon_{ij})_{1 \leq i, j \leq n}$ of i.i.d.\ Bernoulli random variables with success probability $p \in (0, 1)$. Assume $f$ and $g$ are continuously differentiable and the system trajectory is supported on a space of dimension $m \ll n$, where $n$ is the number of nodes. Denote by $y_1, \dots, y_m$ the spatial modes and by $(x_{\varepsilon}(t))_{t \in T}$ the trajectory, over a compact time domain $T$, of the perturbed system
\begin{equation} \label{noisy-eq}
\frac{dx_i(t)}{dt} = f(x_i(t)) + \sum_{j=1}^n (a_{ij} + \varepsilon_{ij})\, g(x_i(t), x_j(t)).
\end{equation}
Then:
\begin{itemize}
    \item If $p \leq \kappa\, n^{-(1+\alpha)}$ for some $\alpha > 0$, then
    \begin{equation}
    \lim_{n \to \infty} \mathbb{E}\Big[\sup_{t \in T}\| x(t) - x_{\varepsilon}(t)\|\Big] = 0.
    \end{equation}
    \item If $p = \kappa/n$, then there exists $M>0$ such that, for all $n \geq 2$,
    \begin{equation}
    \mathbb{E}\Big[\sup_{t \in T} \| x(t) - x_{\varepsilon}(t)\|\Big] \leq M.
    \end{equation}
    \item If $p > \kappa/n$ and $\|g\|_{L_1} > \delta$, then, for all $n>2$,
    \begin{equation}
    \mathbb{E}\Big[\sup_{t \in T} \| x(t) - x_{\varepsilon}(t)\|\Big] > \delta.
    \end{equation}
\end{itemize}
\end{proposition}
\begin{proof}
Denote by $Y$ the matrix whose rows are the reduced-space basis vectors of the system trajectory, and by $E$ the noise matrix, that is,
\begin{equation}
Y = \begin{pmatrix} y_1^{\top} \\ \vdots \\ y_m^{\top} \end{pmatrix},
\qquad
E = \begin{pmatrix} \varepsilon_1 \\ \vdots \\ \varepsilon_n \end{pmatrix},
\quad \text{with} \quad \varepsilon_i = (\varepsilon_{ij})_{j \leq n}.
\end{equation}
Given a perturbed adjacency matrix $\hat{A} = A + E$, we have, for $k \leq m$,
\begin{equation}
\|\hat{A} y_k - A y_k\|_{1} = \| E y_k \|_{1}.
\end{equation}
Furthermore, setting without loss of generality $x(0) = 0$ and $T=(0, 1)$, we have
\begin{equation}
\begin{aligned}
    \sup_{t \in T}\|x(t) -x_{\varepsilon}(t) \|_{1}
    & = \sup_{t \in T} \Big\| \int_0^{t} \sum_{i, j}\varepsilon_{ij}\, g(x_i(s), x_{j}(s)) \, ds \Big\|_{1} \\
    & \leq \sup_{t \in T} \int_0^t \Big\| \sum_{i, j}\varepsilon_{ij}\, g(x_i(s), x_{j}(s)) \Big\|_{1} \, ds \\
    & \leq \int_0^{1} \Big\| \sum_{i, j}\varepsilon_{ij}\, g(x_i(s), x_{j}(s)) \Big\|_{1} \, ds,
\end{aligned}
\end{equation}
leading to
\begin{equation}
\mathbb{E} \Big[\sup_{t \in T}\|x(t) -x_{\varepsilon}(t) \|_{1} \Big] \leq \mathbb{E} \Big[ \int_0^{1} \Big\| \sum_{i, j} \varepsilon_{ij}\, g(x_i(s), x_{j}(s)) \Big\|_{1} \, ds \Big].
\end{equation}
By regularity of $g$, $x$, $x_{\varepsilon}$ and Fubini's theorem,
\begin{equation}
\mathbb{E} \Big[\sup_{t \in T} \|x(t) -x_{\varepsilon}(t) \|_{1} \Big] \leq \int_0^{1} \mathbb{E} \Big\| \sum_{i, j} \varepsilon_{ij}\, g(x_i(s), x_{j}(s)) \Big\|_{1} \, ds.
\end{equation}
Hence, by Proposition~2 in Section~C of \citet{prasse2022predicting}, it is enough to show that, for each $k \leq m$,
\begin{equation}
\mathbb{E}[\| E y_k \|_{1}] \underset{n \to \infty}{\longrightarrow} 0,
\end{equation}
which is equivalent to
\begin{equation}
\forall\, i \geq 1, \quad \mathbb{E}[\| Y \varepsilon_i \|_{1} ] \underset{n \to \infty}{\longrightarrow} 0.
\end{equation}
By H\"older's inequality,
\begin{equation}
\mathbb{E}[\| Y \varepsilon_i \|_{1} ] \leq np \max_k \|y_k\|_{\infty} \leq \frac{1}{n^{\alpha}} \underset{n \to \infty}{\longrightarrow} 0.
\end{equation}
The result also holds for $\| \cdot \|_2$, since $\| \cdot \|_2 \leq \| \cdot \|_1$. Similar reasoning yields the case $p = \kappa/n$.

Finally, for the case $p>\kappa/n$ and $\|g\|_{L_1} > \delta$, let
\begin{equation}
\tau = \inf \big\{s>0 :\ |g(x_1(s), x_2(s))| > \delta \big\}.
\end{equation}
Then $0 < \tau < \infty$, thanks to the regularity of $g$ and the fact that the considered differential system is autonomous. Hence,
\begin{equation}
\begin{aligned}
 \mathbb{E}\Big[\sup_{t \in T}\| x(t) - x_{\varepsilon}(t)\|_1\Big]
 & \geq \mathbb{E}\Big[\int_0^{\tau} \sum_{i, j} \varepsilon_{ij}\, |g(x_i(s), x_j(s))| \, ds \Big] \\
 & \geq \tau \delta \sum_{i, j} \mathbb{E}[\varepsilon_{ij}] \\
 & \geq \delta \kappa \\
 & \geq \delta.
\end{aligned}
\end{equation}
\end{proof}

\begin{proposition}[Gaussian noise] \label{prop:gauss}
Consider a noise matrix $\varepsilon = (\varepsilon_{ij})_{1 \leq i, j \leq n}$ of i.i.d.\ centred Gaussian random variables with variance $\sigma^2 > 0$. Under the same assumptions and notation as in Proposition~\ref{prop:discrete}, with $x_\varepsilon$ the trajectory of the perturbed system \eqref{noisy-eq}:
\begin{itemize}
    \item If $\sigma \leq \kappa\, n^{-(1+\alpha)}$ for some $\alpha > 0$, then
    \begin{equation}
    \lim_{n \to \infty} \mathbb{E}\Big[\sup_{t \in T}\| x(t) - x_{\varepsilon}(t)\|\Big] = 0.
    \end{equation}
    \item If $\sigma = \kappa/n$, then there exists $M>0$ such that, for all $n \geq 2$,
    \begin{equation}
    \mathbb{E}\Big[\sup_{t \in T} \| x(t) - x_{\varepsilon}(t)\|\Big] \leq M.
    \end{equation}
    \item If $\sigma > \kappa/n$ and $\|g\|_{L_1} > \delta$, then, for all $n>2$,
    \begin{equation}
    \mathbb{E}\Big[\sup_{t \in T} \| x(t) - x_{\varepsilon}(t)\|\Big] > \delta.
    \end{equation}
\end{itemize}
\end{proposition}
\begin{proof}
The proof proceeds as for Proposition~\ref{prop:discrete}, except that the noise is no longer non-negative. Since $\mathbb{E}|\varepsilon_{ij}| = \sigma \sqrt{2/\pi}$, we obtain
\begin{equation}
\begin{aligned}
\mathbb{E}[\| Y \varepsilon_i \|_{1} ]
 & \leq \Big(\sum_j \mathbb{E}|\varepsilon_{ij}| \Big) \max_k \|y_k\|_{\infty} \\
 & = \sqrt{2/\pi}\; n \sigma \max_k \|y_k\|_{\infty} \leq \frac{\sqrt{2/\pi}}{n^{\alpha}} \underset{n \to \infty}{\longrightarrow} 0.
\end{aligned}
\end{equation}
The remaining cases follow analogously.
\end{proof}

\subsection{Practical implications}

Many networked dynamical systems exhibit structural invariances that constrain their node trajectories to evolve on (or near) a manifold of substantially lower dimension than the number of nodes. Although the ambient state space scales with network size, the effective dynamical complexity often remains comparatively low. This property, satisfied by several widely studied network models \citep{prasse2022predicting}, has important consequences for forecasting. In particular, our theoretical results show that, for a broad class of such systems, moderate perturbations of the underlying topology do not fundamentally compromise predictability; low structural uncertainty does not render forecasting infeasible. These insights motivate the development of forecasting schemes that are inherently robust to topology perturbations. In the following sections, we propose such a method and demonstrate its empirical effectiveness.

% =====================================================================
\section{Network coreset forecasting} \label{sec:forecast}
% =====================================================================

The analysis in Section~\ref{sec:thery-sensitivity} establishes that, under certain noise regimes, forecasting network dynamics remains feasible. Motivated by this characterization, we now design a forecasting scheme that explicitly aims to preserve predictability in the presence of topology perturbations. Our approach, termed Network Coreset Forecasting (NCF), leverages probabilistic reduction via Bayesian coresets to identify a compact set of representative node embeddings, which are then evolved in time for efficient and robust prediction. The key problem is thus how to efficiently down-sample the processed node features for accurate prediction while keeping the sensitivity to topology perturbations as small as possible. Classical approaches such as max-pooling \citep{hamilton2017inductive} or low-rank approximations \citep{savas2011clustered} suffer from either poor performance or high computational cost. Indeed, the nodes with the highest values at different snapshots may be very different from those that should be tracked to approximate the system trajectory.

\begin{table}[ht]
\caption{Algorithmic complexity per time step and robustness comparison. $n$ is the number of nodes, $e$ the number of edges, and $m$ the coreset size ($m \ll n$).}
\label{tab:complexity}
\centering
\small
\setlength{\tabcolsep}{4pt}
\begin{tabular}{llcc}
\toprule
Method & Robustness & Training & Inference \\
\midrule
Spectral Denoising & High & $O(n^3)$ & $O(n^2)$ \\
Attention Denoising & Moderate & $O(n^2)$ & $O(n^2)$ \\
GNN Denoising & Low--Mod. & $O(n + e)$ & $O(n)$ \\
\midrule
\textbf{NCF (Ours)} & \textbf{High} & $\mathbf{O(n + e)}$ & $\mathbf{O(m)}$ \\
\bottomrule
\end{tabular}
\end{table}

Spectral node selection, in contrast, has desirable robustness properties but incurs a high computational cost of $O(n^3)$ operations. We therefore leverage a probabilistic representation of the network time series, selecting the nodes that best approximate the distribution of the whole system trajectory. Specifically, we consider a Bayesian setting in which the network time series are realizations of a given distribution, and we identify a subset of nodes $\{i_k\}_{k \leq m}$ such that the posterior given the embeddings of these nodes is closest to the full posterior; that is, we identify a Bayesian coreset \citep{campbell2019automated, huggins2016coresets}. Below we describe the components of the proposed method, illustrated in Figure~\ref{fig:net}; pseudo-code is given in Appendix~\ref{app:algo}, and Table~\ref{tab:complexity} gives an informal summary of state-of-the-art approaches.

\begin{figure}[t]
    \centering
    \begin{subfigure}[b]{0.66\textwidth}
        \centering
        \includegraphics[width=\linewidth]{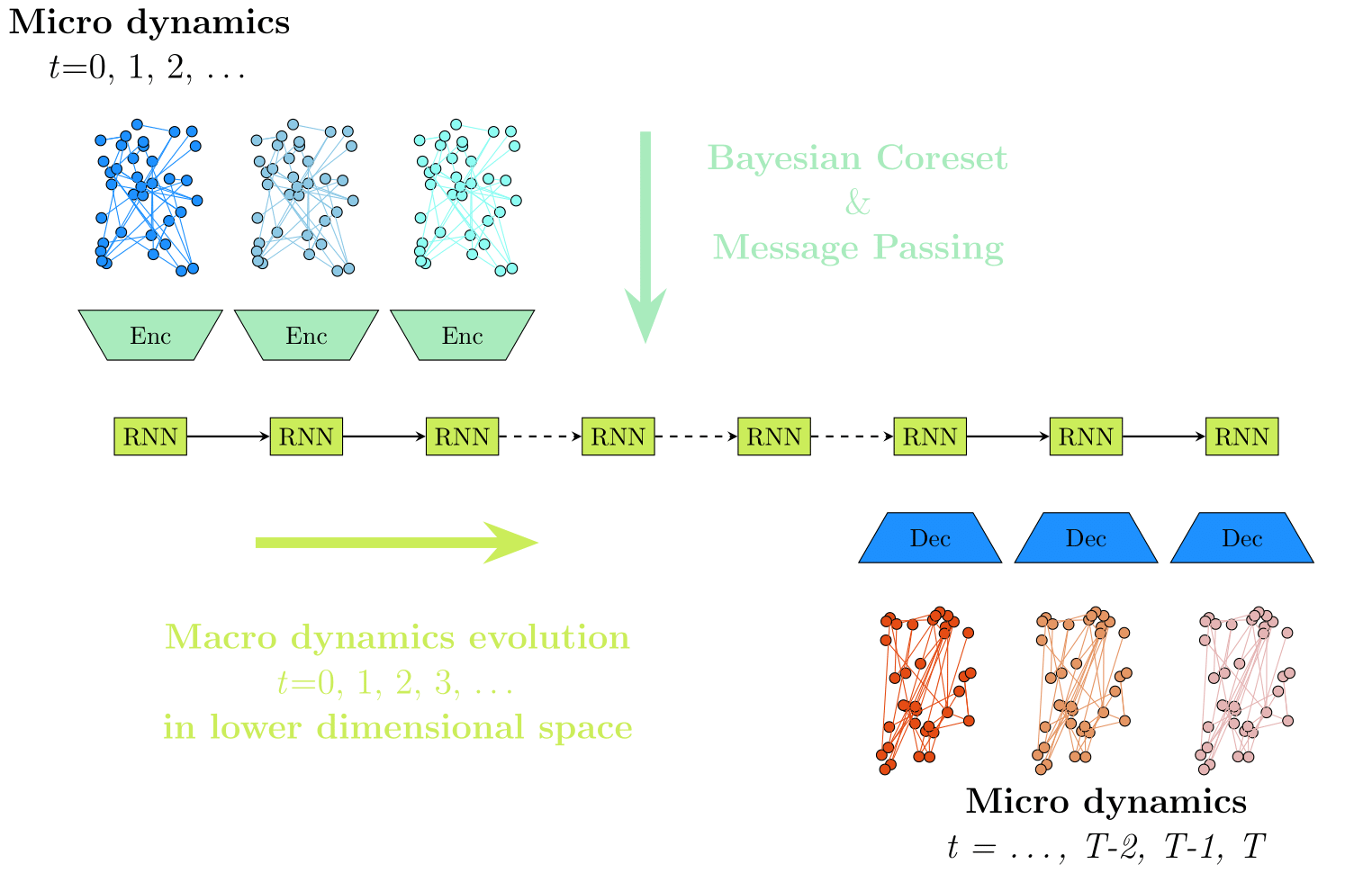}
        \caption{}
        \label{fig:sub1}
    \end{subfigure}
    \hfill
    \begin{subfigure}[b]{0.28\textwidth}
        \centering
        \includegraphics[width=0.8\linewidth]{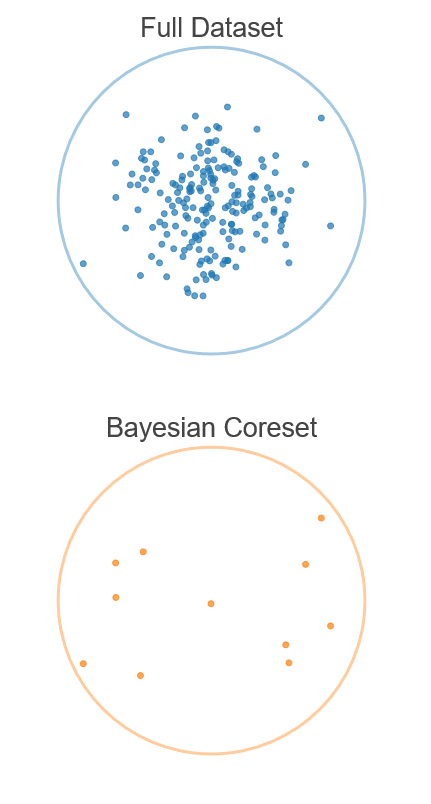}
        \caption{}
        \label{fig:sub2}
    \end{subfigure}
    \caption{(a) Network Coreset Forecasting scheme. (b) Coreset selection.}
    \label{fig:net}
    \alttext{Panel (a) is a schematic. Three network snapshots at successive times, labelled micro dynamics, pass through encoders, with Bayesian coreset selection and message passing, into a chain of recurrent neural network cells that evolve the macro dynamics in a lower-dimensional space; decoders then map the last cells back to three full network snapshots at times T-2, T-1, and T. Panel (b) shows two circles: one contains a dense cloud of points labelled full dataset, the other a sparse subset of about ten points labelled Bayesian coreset.}
\end{figure}

\subsection{Bayesian coreset approximation} \label{sec:coreset}

Bayesian coresets have been developed to reduce the cost of Bayesian inference on large datasets without compromising accuracy \citep{campbell2019automated}. Consider a dataset $(x_i)_{i \leq n}$ of $n$ observations, a likelihood $p(x_i \mid \theta)$ for each observation given the parameter $\theta \in \Theta \subseteq \mathbb{R}^d$, and a prior density $\pi_0$ on $\Theta$. The Bayesian posterior is
\begin{equation}
\pi(\theta) := \frac{1}{Z} \exp\big( \mathcal{L}(\theta) \big)\, \pi_0(\theta),
\end{equation}
where $\mathcal{L}(\theta) := \sum_{i=1}^n \mathcal{L}_i(\theta)$ with $\mathcal{L}_i(\theta) := \log p(x_i \mid \theta)$, and $Z := \int \exp(\mathcal{L}(\theta))\, \pi_0(\theta)\, \mathrm{d}\theta$. The Bayesian coreset framework seeks weights $(w_i)_{i \leq n}$ solving
\begin{equation} \label{coreset-eq}
\begin{aligned}
\min_{w \in \mathbb{R}^n}\ & \Big\| \mathcal{L} - \sum_{i=1}^n w_i\mathcal{L}_i \Big\|_{\pi} \\
\text{s.t.}\ & w \geq 0, \quad \sum_{i=1}^n \mathbb{I}[w_i > 0] \leq m,
\end{aligned}
\end{equation}
where $\| \cdot \|_{\pi}$ is a functional norm involving a scaling by the posterior $\pi$. In our setting, we consider the (embedded) trajectory $(x_i(t_1), \dots, x_i(t_{\ell}))$ of each node $i \leq n$ as a multi-dimensional realization of a probability distribution, where $\ell$ is the predicted sequence length, and we look for the subset of nodes that best summarizes the whole network trajectory segment. Importantly, problem \eqref{coreset-eq} can be relaxed \citep{campbell2019automated} to
\begin{equation} \label{relaxed-pb}
\begin{aligned}
\min_{w \in \mathbb{R}^n}\ & \Big\| \mathcal{L} - \sum_{i=1}^n w_i\mathcal{L}_i \Big\|_{\pi} \\
\text{s.t.}\ & w \geq 0, \quad \sum_{i=1}^n \sigma_i w_i = \sigma,
\end{aligned}
\end{equation}
where $\sigma_i := \|\mathcal{L}_i\|_{\pi}$ and $\sigma := \sum_{i=1}^n \sigma_i$. This yields a continuous optimization problem with a more regular solution mapping, which can be solved by a Frank--Wolfe-type algorithm \citep{jaggi2013revisiting, campbell2019automated}; see \citet{campbell2019automated} for details.

To simplify the algorithm and reduce the computational burden, we approximate the data distribution as Gaussian and adopt a Gaussian prior. As functional norm, we use the Fisher information distance induced by the inner product
\begin{equation}
\langle \mathcal{L}_i , \mathcal{L}_j \rangle_{\pi} := \mathbb{E}_{\theta \sim \pi}\big[\nabla_\theta \mathcal{L}_i(\theta)^\top \nabla_\theta \mathcal{L}_j(\theta)\big],
\end{equation}
that is,
\begin{equation}
\|\mathcal{L}_i - \mathcal{L}_j \|_{\pi} = \Big(\mathbb{E}_{\theta \sim \pi}\big\| \nabla_{\theta}\mathcal{L}_i(\theta) - \nabla_{\theta}\mathcal{L}_j(\theta) \big\|_2^2\Big)^{1/2}.
\end{equation}

To reduce the number of observations while preserving the posterior, we assign each realization a \emph{sensitivity} quantifying its contribution to the inference. We illustrate this construction on a Gaussian model, for which the sensitivities admit a closed form.

\begin{example}[Coresets under a Gaussian model] \label{ex:gaussian}
Consider the posterior inference of an unknown mean $\mu \sim \mathcal{N}(\mu_0, I)$ from observations $(x_i)_{i \leq n}$. The posterior is itself a multivariate Gaussian with mean $\mu_\pi$ and covariance $\Sigma_\pi$,
\begin{equation}
\begin{gathered}
    \mu \mid (x_i)_{i=1}^n \sim \mathcal{N}(\mu_\pi, \Sigma_\pi), \\
    \Sigma_\pi = \frac{1}{1 + n} I,
    \qquad
    \mu_\pi = \Sigma_\pi \Big( \mu_0 + \sum_{i=1}^n x_i \Big),
\end{gathered}
\end{equation}
from which the sensitivity $\sigma_i$ of each realization follows in closed form,
\begin{equation} \label{eq:sensitivity}
    \sigma_i = \frac{1}{n} \left( 1 + \frac{(x_i - \bar{x})^\top (x_i - \bar{x})}{\frac{1}{n} \sum_{j=1}^n x_j^\top x_j - \bar{x}^\top \bar{x}} \right),
\end{equation}
with $\bar{x} := \frac{1}{n} \sum_{i=1}^n x_i$. Intuitively, the sensitivity grows with the squared deviation of $x_i$ from the empirical mean $\bar{x}$, so that atypical observations are preferentially retained in the coreset.
\end{example}

\begin{remark}[Computational complexity]
Computing the sensitivities in \eqref{eq:sensitivity} scales as $O(n^2)$, already an improvement over classical low-rank approximations, which scale as $O(n^3)$. To further improve scalability, we compute the norms via \emph{random projections}, following \citet{campbell2019automated}, reducing the cost to $O(nq)$, where $q$ is the dimension of the projection space.
\end{remark}

\subsection{Probabilistic graph embedding}

Following previous work \citep{liu2022spatial, liu2024spatial}, we extract node embeddings that incorporate graph information using a GNN \citep{kipf2017semi}. Specifically, we train a graph convolutional encoder-decoder network, in which the encoder performs message passing between nodes by leveraging the network topology, and the decoder diffuses the updated states of the coreset-selected nodes. To this end, we first compute the coresets (the nodes retained in the reduced space) on the training data, with trajectories divided according to the forecasting range (sequence length). We then train the graph decoder to estimate the updates of the nodes discarded during the reduction step. Once this graph autoencoder is trained, we use its encoder to embed the node features before recomputing a new set of coresets, which are then evolved in time by training a sequence-to-sequence model, as described in the next subsection.

\subsection{Distributional temporal evolution}

\begin{figure}[ht]
  \centering
  \includegraphics[width=0.85\textwidth]{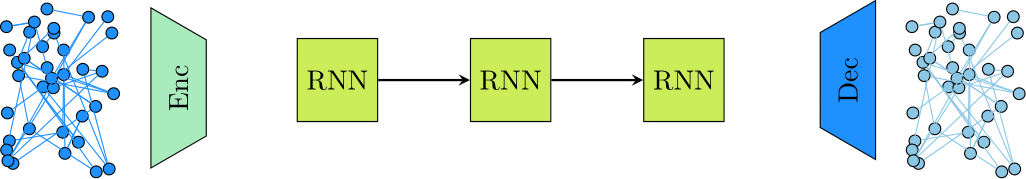}
  \caption{Time evolution in the reduced space.}
  \label{fig:rnn}
  \alttext{Schematic. A network snapshot passes through an encoder into a chain of three recurrent neural network cells linked by arrows, and a decoder then maps the result back to a full network snapshot.}
\end{figure}

Once the embedded node subsets are extracted, we train a sequence-to-sequence model to capture the temporal evolution, as illustrated in Figure~\ref{fig:rnn}. For simplicity, we choose a lightweight long short-term memory (LSTM) network \citep{cho2014learning}. As a result of the reduction in dimensionality, the computational cost of modelling the temporal evolution is considerably reduced, enabling scalability to large networks. Such a reduction is necessary because the complexity of effective sequence-to-sequence models (RNNs, Transformers) is typically $O(n^2)$, where $n$ is the dimension of the feature space. In the case of RNNs such as LSTMs, this arises from the standard choice of a hidden-state dimension that scales with the input dimension.

Once predictions in the reduced space are obtained, the node updates are diffused using the decoder. Given the probabilistic formulation of the model reduction component, the number of retained nodes may vary slightly across trajectory segments. Hence, we use the size of the largest coreset as the RNN input dimension and pad the inputs corresponding to smaller coresets with the mean encoded value.

\begin{remark}[Model reduction error bound]
Bayesian coreset-based model reduction enjoys competitive error bounds with respect to classical computationally efficient network reduction schemes. More precisely, for a confidence level $1-\alpha$ with $\alpha \in (0, 1)$, \citet{campbell2019automated} derive the bound
\begin{equation}
\Big\| \mathcal{L} - \sum_{i=1}^n w_i\mathcal{L}_i \Big\|_{\pi} \leq \frac{\sigma \bar{\eta}}{\sqrt{m}}\Big(1+\sqrt{2 \log \frac{1}{\alpha}}\Big),
\end{equation}
where
\begin{equation}
\bar{\eta}:=\max_{i, j \leq n}\Big\|\frac{\mathcal{L}_i}{\sigma_i}-\frac{\mathcal{L}_j}{\sigma_j}\Big\|_{\pi},
\end{equation}
and $\sigma_i$ and $\sigma$ are defined as in Section~\ref{sec:coreset}. This implies that the dimension of the reduced space required to achieve a given accuracy level is chosen adaptively and depends on how well the trajectories align with one another. In contrast, selecting high-degree nodes may lead to an arbitrarily large error.
\end{remark}

% =====================================================================
\section{Node selection analysis} \label{node-analysis}
% =====================================================================

\begin{figure}[t]
  \centering
  \begin{minipage}[t]{0.45\textwidth}
    \centering
    \includegraphics[width=\linewidth]{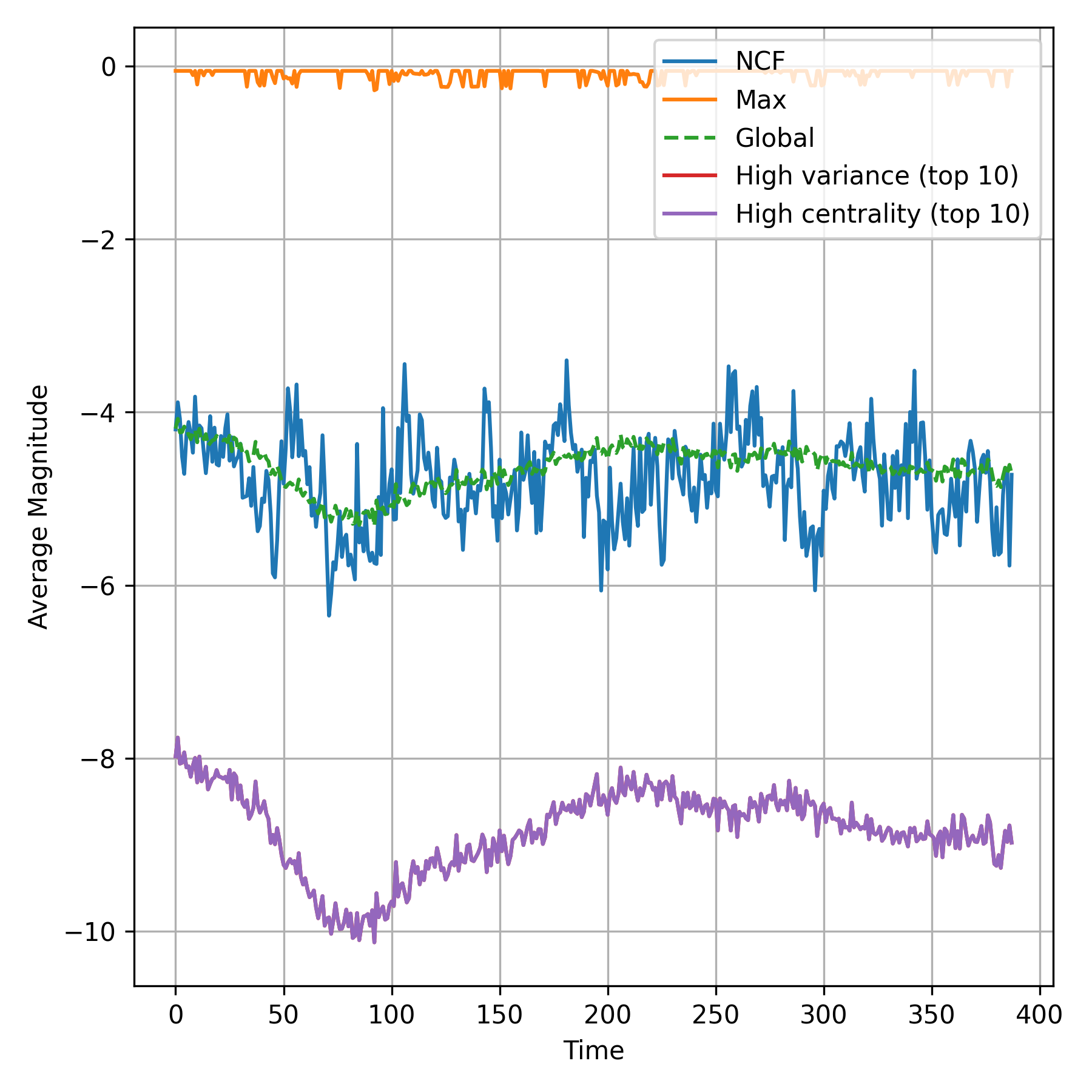}
    \caption{Average value evolution of selected nodes on the Barab\'asi--Albert network.}
    \label{fig:avg-ba}
    \alttext{Line plot of average magnitude against time, from 0 to about 390, with a legend listing NCF, max, global, high variance, and high centrality. The NCF curve fluctuates around the global-average curve near -4.5, the maximal-value curve stays near 0, and the high-centrality curve lies well below, between about -8 and -10.}
  \end{minipage}
  \hfill
  \begin{minipage}[t]{0.45\textwidth}
    \centering
    \includegraphics[width=\linewidth]{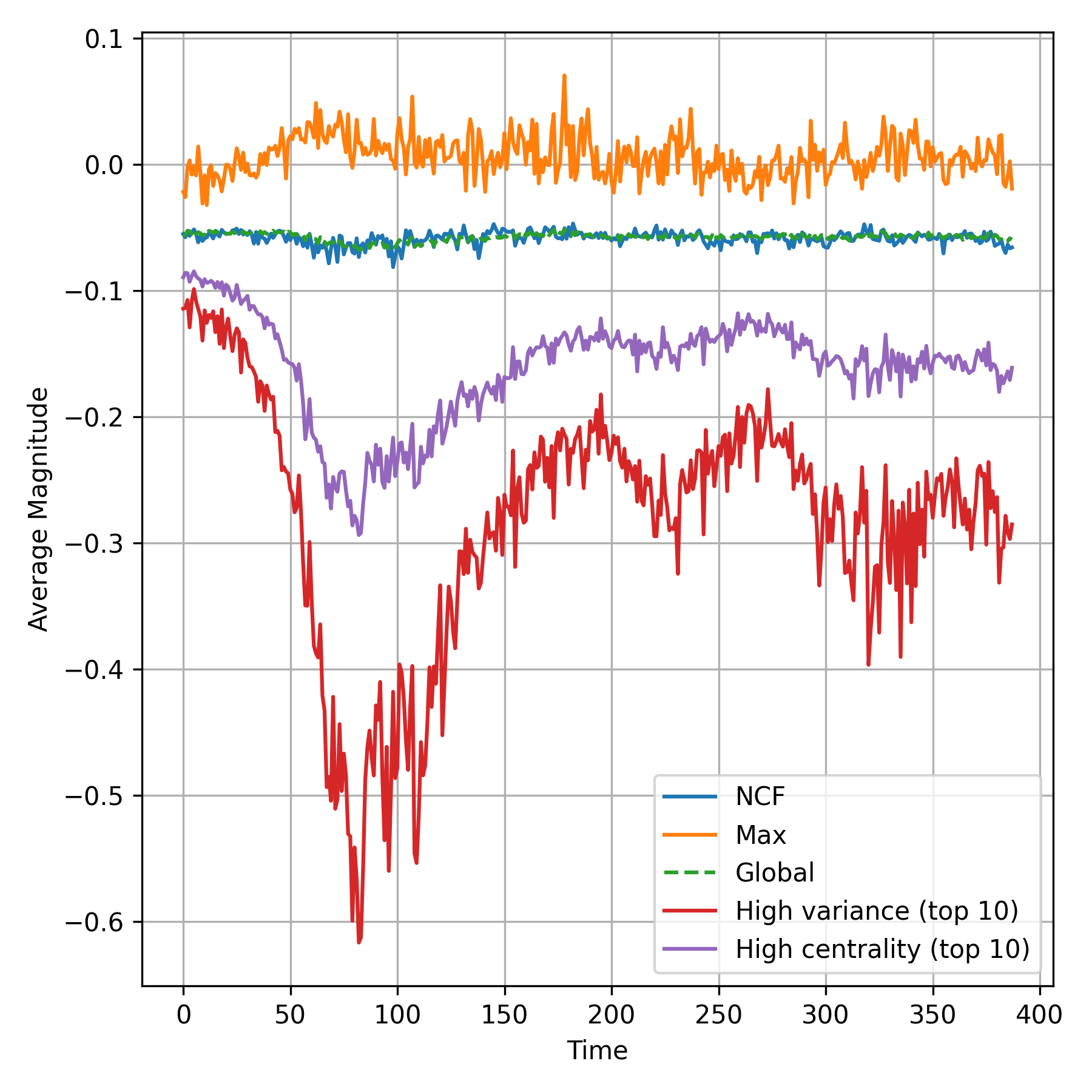}
    \caption{Average value evolution of selected nodes on the social web network.}
    \label{fig:avg-web}
    \alttext{Line plot of average magnitude against time, from 0 to about 390. The NCF curve overlaps the global-average curve near -0.06. The maximal-value curve lies above it, around 0. The high-centrality and high-variance curves lie below it, dipping to about -0.3 and -0.6, respectively, around time 80.}
  \end{minipage}
\end{figure}

\begin{figure}[ht]
  \centering
  \begin{minipage}[t]{0.45\textwidth}
    \centering
    \includegraphics[width=\linewidth]{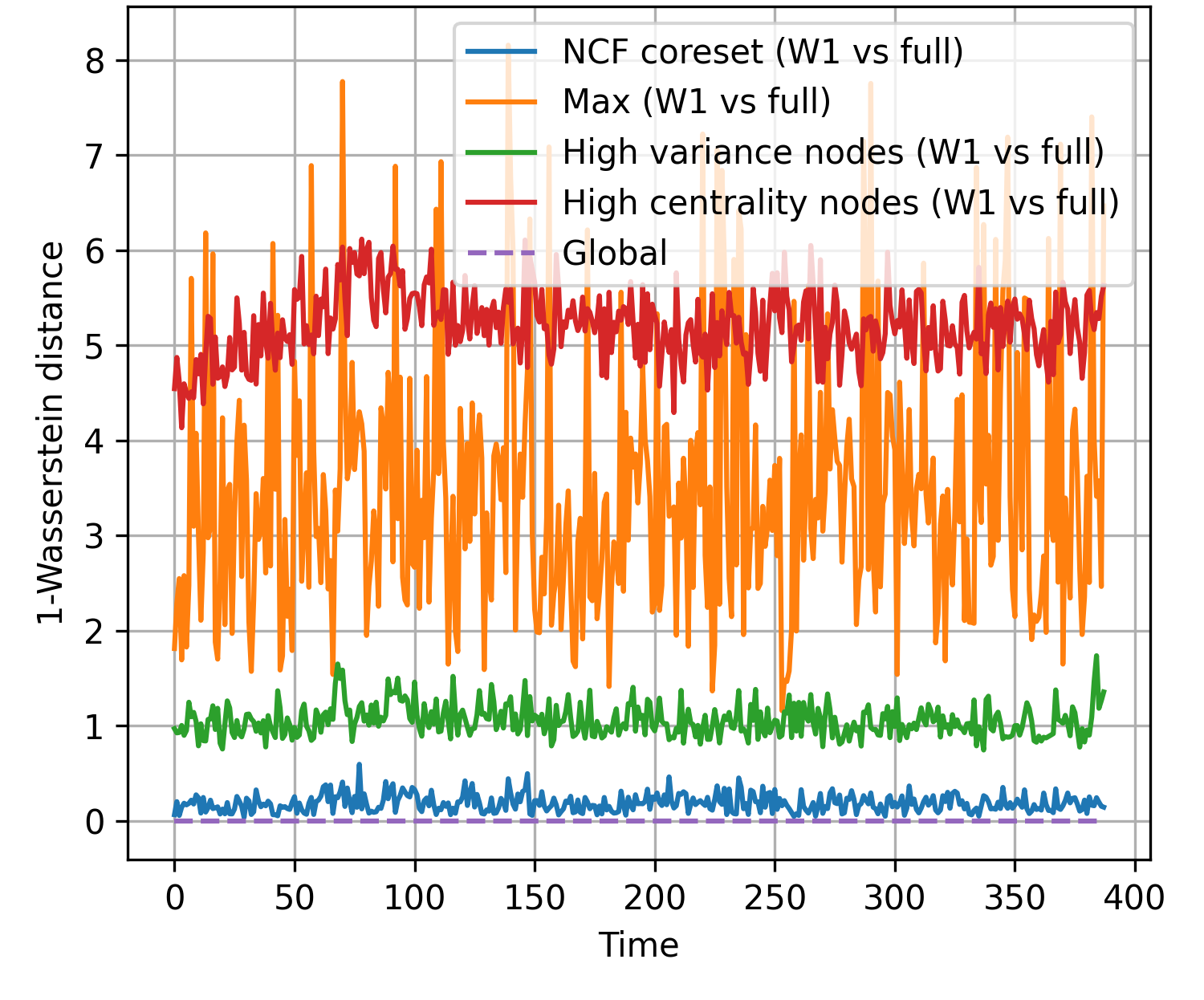}
    \caption{Distributional error evolution for the Barab\'asi--Albert network dynamics.}
    \label{fig:distBA}
    \alttext{Line plot of the 1-Wasserstein distance to the full node distribution against time, from 0 to about 390. The NCF coreset curve is lowest, below about 0.6. High-variance nodes stay near 1, maximal-value nodes fluctuate between about 1 and 8, and high-centrality nodes stay near 5.}
  \end{minipage}
  \hfill
  \begin{minipage}[t]{0.45\textwidth}
    \centering
    \includegraphics[width=\linewidth]{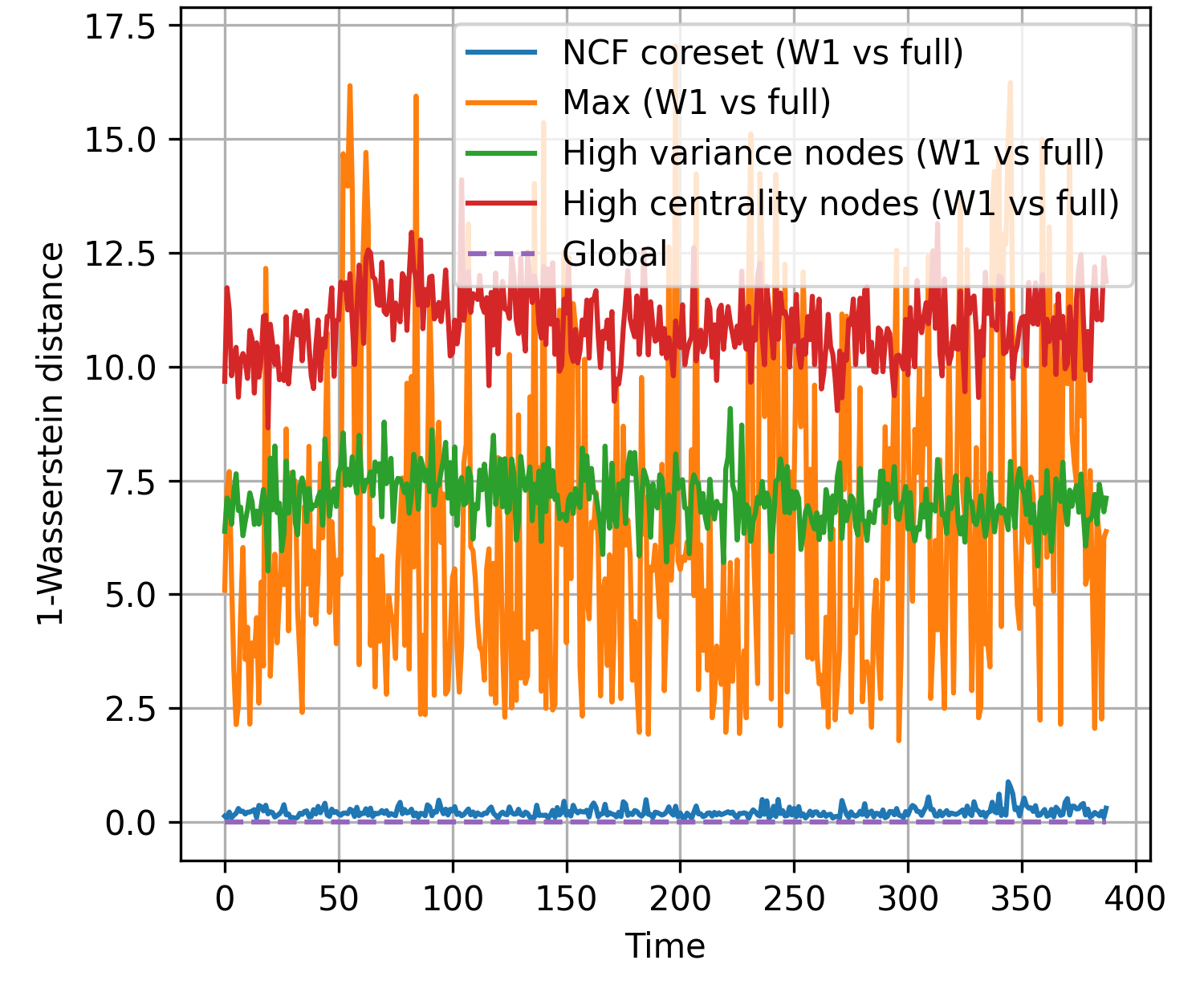}
    \caption{Distributional error evolution for the social web network dynamics.}
    \label{fig:distWeb}
    \alttext{Line plot of the 1-Wasserstein distance to the full node distribution against time, from 0 to about 390. The NCF coreset curve is lowest, below about 1. High-variance nodes stay near 7, maximal-value nodes fluctuate between about 2 and 16, and high-centrality nodes stay near 11.}
  \end{minipage}
\end{figure}

To analyse qualitatively which nodes NCF selects, we compare the average values of the selected nodes over time with the global average, as well as with the average values of the nodes with the highest centrality, the maximal values, and the highest dynamic variance. We report results for a Barab\'asi--Albert network and a social web network from \citet{li2024predicting} in Figures~\ref{fig:avg-ba} and~\ref{fig:avg-web}. Furthermore, we assess how well the distribution of the nodes selected by NCF tracks the global node distribution compared with the other selection methods, reporting the Wasserstein distances over time between the global network values and those of the selected nodes in Figures~\ref{fig:distBA} and~\ref{fig:distWeb}. NCF selects the nodes that best track the global system behaviour, from both the average and the distributional perspectives.

% =====================================================================
\section{Noise scaling analysis} \label{sec:scaling}
% =====================================================================

To investigate the robustness gains achieved by NCF, we analyse how the Bayesian coreset selection error scales with the topology noise level. We show that the error scales at the minimax-optimal rate \citep{vu2013minimax, cai2021optimal} in the noise variance---matching that of spectral denoising up to multiplicative constants---while incurring a computational cost that is orders of magnitude smaller (see Table~\ref{tab:complexity}). Hence, NCF naturally lends itself to robust forecasting of high-dimensional systems.

\begin{proposition}[Scaling under discrete noise] \label{prop:scaling-discrete}
Let $A' = A + E$ be the perturbed adjacency matrix, where $E$ is symmetric with independent centred Bernoulli-type entries satisfying $\mathrm{Var}(E_{ij}) = p(1-p)$. Consider the ridge-regularized version of problem \eqref{relaxed-pb}, with penalty $\lambda\|w\|_2^2$ for some $\lambda > 0$, and denote by $w^*_A$ its solution for topology $A$. Assume the log-likelihood $(\theta, H) \mapsto \mathcal{L}(\theta, H)$ has a bounded mixed derivative in operator norm, that is,
\begin{equation}
\sup_H \ \mathbb{E}_{\theta\sim\pi}\big\|\nabla_H\nabla_\theta \mathcal{L}(\theta,H)\big\|_{F\to 2}^2 \le C<\infty,
\end{equation}
where $\|T\|_{F\to 2}$ denotes the operator norm of $T$ as a map from $(\mathbb{R}^{n\times n},\|\cdot\|_F)$ to $(\mathbb{R}^d,\|\cdot\|_2)$. Then
\begin{equation}
\mathbb{E}\,\frac{1}{n}\|w^*_{A'}-w^*_A\|_2^2 = O\big(p (1-p)\big).
\end{equation}
\end{proposition}

\begin{proof}
We sketch the proof, combining the stability properties of the ridge-regularized version of the constrained problem \eqref{relaxed-pb} with matrix Bernstein inequalities.

\paragraph{Diffusion.}
Denote by $D(\cdot)$ the diffusion layer applied by the graph neural network, and define the diffused trajectories
\begin{equation}
H_t(A) = D(A) X_t, \qquad \|H(A)\|_{\mathsf F}^2 = \sum_{t=1}^T \|H_t(A)\|_{\mathsf F}^2,
\end{equation}
where $X_t = x(t)$.
Since $D(\cdot)$ is locally Lipschitz with constant $L_D$,
\begin{equation}
\|H_t(A') - H_t(A)\|_{\mathsf F} = \|(D(A') - D(A)) X_t \|_{\mathsf F} \le L_D \|E\|_{2\to2} \|X_t\|_{\mathsf F}.
\end{equation}
Summing over $t$,
\begin{equation}
\|H(A') - H(A)\|_{\mathsf F}^2 \le L_D^2 \|E\|_{2\to2}^2 \sum_{t=1}^T \|X_t\|_{\mathsf F}^2.
\end{equation}
Taking expectations and using the matrix Bernstein inequality \citep{tropp2012user},
\begin{equation} \label{Diff-lip}
\mathbb{E}\|H(A') - H(A)\|_{\mathsf F}^2 \;\lesssim\; L_D^2\, p(1-p)\, n \sum_{t=1}^T \|X_t\|_{\mathsf F}^2.
\end{equation}

\paragraph{Score (log-likelihood) feature.}
To simplify notation, we drop the dependence of $\mathcal{L}$ on $\theta$ where unambiguous. By the integral mean-value theorem,
\begin{equation}
\nabla_\theta \mathcal L(\theta, H+\Delta H) - \nabla_\theta \mathcal L(\theta, H)
= \int_0^1 \nabla_H \nabla_\theta \mathcal L\big(\theta, H + s \Delta H\big)\,\Delta H \, ds.
\end{equation}
Using Jensen's inequality and the curvature bound, we get
\begin{equation} \label{likeli-bound}
\mathbb{E}\|\mathcal{L}_{A'} - \mathcal{L}_A\|_{\pi}^2 \le C\, \mathbb{E}\|H(A') - H(A)\|_{\mathsf F}^2.
\end{equation}

\paragraph{NCF weights.}
For $w \in \mathbb{R}^n_+$, let $\Phi(w) := \sum_{i=1}^n w_i \mathcal{L}_i$, let $s := (\sigma_1, \dots, \sigma_n)^\top$, and write $w = w^*_A$, $w' = w^*_{A'}$, $\mathcal{L} = \mathcal{L}_A$, $\mathcal{L}' = \mathcal{L}_{A'}$, and $\Delta_{\mathcal{L}} := \mathcal{L}' - \mathcal{L}$. By the Karush--Kuhn--Tucker (KKT) conditions, there exist multipliers $\mu,\mu'\in\mathbb{R}$ and $u\in N_{\mathbb{R}^n_+}(w)$, $u'\in N_{\mathbb{R}^n_+}(w')$ such that
\begin{equation}
\begin{gathered}
0 = \Phi^*(\Phi w-\mathcal{L}) + \lambda w + \mu s + u, \\
0 = \Phi^*(\Phi w'-\mathcal{L}') + \lambda w' + \mu' s + u',
\end{gathered}
\end{equation}
where $N_{\mathbb{R}^n_+}$ denotes the normal cone to $\mathbb{R}^n_+$. Subtracting,
\begin{equation}
(\Phi^*\Phi + \lambda I)(w'-w) - \Phi^*\Delta_{\mathcal{L}} + (\mu'-\mu)s + (u'-u) = 0.
\end{equation}
Taking the inner product with $\Delta:=w'-w$,
\begin{equation}
\langle \Delta,(\Phi^*\Phi+\lambda I)\Delta\rangle
= \langle \Delta,\Phi^*\Delta_{\mathcal{L}}\rangle - (\mu'-\mu)\, s^\top \Delta - \langle \Delta, u'-u\rangle.
\end{equation}
Because $s^\top w'=s^\top w=\sigma$, we have $s^\top\Delta=0$, so the equality-multiplier term vanishes. Monotonicity of the normal cone mapping implies $\langle \Delta, u'-u\rangle \ge 0$, hence
\begin{equation}
\langle \Delta,(\Phi^*\Phi+\lambda I)\Delta\rangle \le \langle \Delta,\Phi^*\Delta_{\mathcal{L}}\rangle.
\end{equation}
Since $\Phi^*\Phi\succeq0$, the left-hand side is at least $\lambda\|\Delta\|_2^2$, and by Cauchy--Schwarz the right-hand side is at most $\|\Delta\|_2\|\Phi^*\Delta_{\mathcal{L}}\|_2$. Combining and dividing by $\|\Delta\|_2$ (if nonzero) gives
\begin{equation} \label{weights}
\|\Delta\|_2 \le \frac{1}{\lambda}\|\Phi^*\Delta_{\mathcal{L}}\|_2 \le \frac{\|\Phi^*\|_{2\to2}}{\lambda}\|\Delta_{\mathcal{L}}\|_\pi.
\end{equation}

\paragraph{Synthesis.}
From \eqref{Diff-lip}, \eqref{likeli-bound}, and \eqref{weights},
\begin{equation}
\begin{aligned}
\mathbb{E}\|w^*_{A'} - w^*_A\|_2^2
 & \lesssim \left(\frac{\|\Phi^*\|_{2\to2}}{\lambda}\right)^2 C\, L_D^2\, p(1-p)\, n \sum_{t=1}^T \|X_t\|_{\mathsf F}^2 \\
 & = O\big(n p (1-p)\big).
\end{aligned}
\end{equation}
\end{proof}

\begin{proposition}[Scaling under Gaussian noise] \label{prop:scaling-gauss}
Let $A' = A + \sigma Z$ be the perturbed adjacency matrix, where $Z$ is symmetric with independent standard Gaussian entries. Under the assumptions of Proposition~\ref{prop:scaling-discrete},
\begin{equation}
\mathbb{E}\,\frac{1}{n}\|w^*_{A'}-w^*_A\|_2^2 = O(\sigma^2).
\end{equation}
\end{proposition}

\begin{proof}
The argument is the same as in the discrete case; only the noise scaling changes. The noise model enters only through $\mathbb{E}\|E\|_{2\to2}^2$ in
\begin{equation}
\mathbb{E}\|H(A') - H(A)\|_{\mathsf F}^2 \le L_D^2\, \mathbb{E}\|E\|_{2\to2}^2 \sum_{t=1}^T \|X_t\|_{\mathsf F}^2.
\end{equation}
For Gaussian noise, by the matrix Bernstein inequality,
\begin{equation}
\mathbb{E}\|E\|_{2\to2}^2 = \sigma^2\, \mathbb{E}\|Z\|_{2\to2}^2 = O(n\sigma^2).
\end{equation}
Substituting into the corresponding bound yields the result.
\end{proof}

% =====================================================================
\section{Forecasting numerical results} \label{sec:numerics-results}
% =====================================================================

We evaluate the proposed method on the real-world traffic forecasting datasets made publicly available by \citet{guo2021learning}. Traffic forecasting is a major practical problem that requires robust forecasting schemes, given the many sources of noise that can induce topology changes, such as weather events, traffic accidents, and road closures for maintenance. We compare against several state-of-the-art methods. First, we compare against D2STGNN \citep{shao2022decoupled}, which was recently shown to perform best across datasets in the benchmarking study of \citet{liu2023largest}. Furthermore, we compare against ASTGNN \citep{guo2021learning}, DiskNet \citep{li2024predicting}, and \texttt{mspace} \citep{rahmannode}, which were proposed to handle the heterogeneity of spatio-temporal graph data.

\begin{figure}[ht]
  \centering
  \begin{minipage}[t]{0.45\textwidth}
    \centering
    \includegraphics[width=\linewidth]{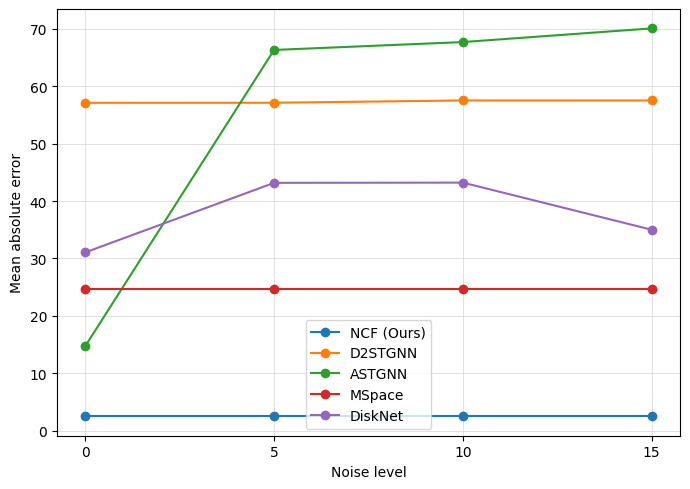}
    \caption{Test error evolution on PEMS03, with 30\% of the test data corrupted by discrete noise.}
    \label{fig:p3}
    \alttext{Line plot of mean absolute error against noise level (0, 5, 10, and 15) for NCF, D2STGNN, ASTGNN, MSpace, and DiskNet. The NCF curve is flat and lowest, at about 2.5. MSpace is flat near 25, D2STGNN is flat near 57, DiskNet lies between about 31 and 43, and ASTGNN rises from about 15 to about 70.}
  \end{minipage}
  \hfill
  \begin{minipage}[t]{0.45\textwidth}
    \centering
    \includegraphics[width=\linewidth]{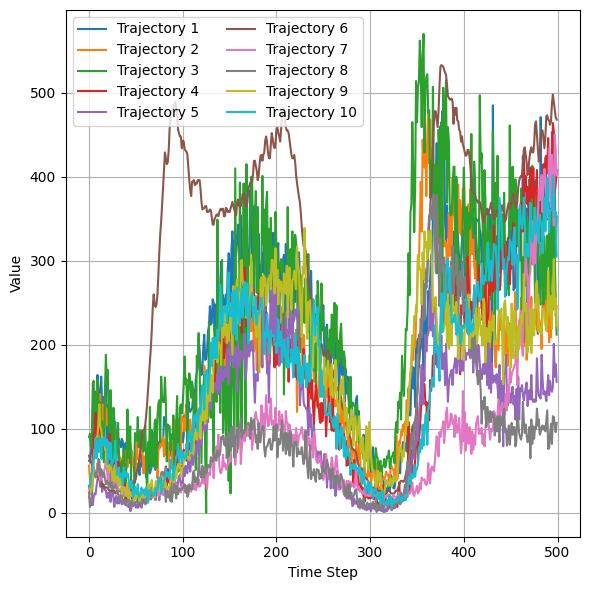}
    \caption{State trajectories from the PEMS04 dataset.}
    \label{fig:p4}
    \alttext{Line plot of ten strongly oscillating traffic trajectories over 500 time steps, with values between 0 and about 570 and two broad peaks.}
  \end{minipage}
\end{figure}

\begin{figure}[ht]
  \centering
  \begin{minipage}[t]{0.45\textwidth}
    \centering
    \includegraphics[width=\linewidth]{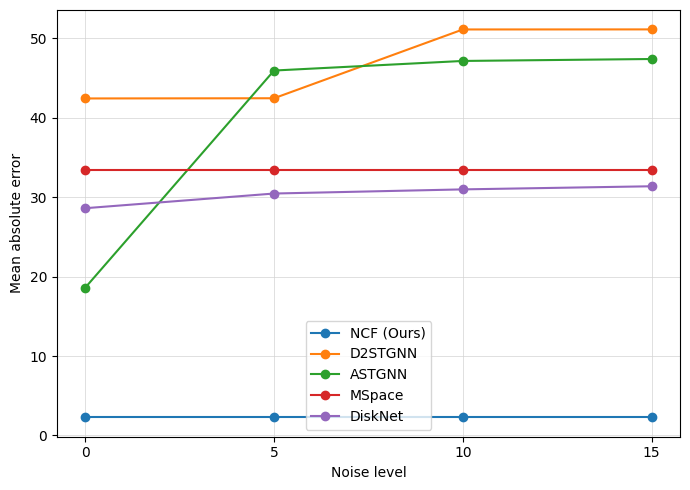}
    \caption{Test error evolution on PEMS04, with 30\% of the test data corrupted by discrete noise.}
    \label{fig:p5}
    \alttext{Line plot of mean absolute error against noise level (0, 5, 10, and 15) for NCF, D2STGNN, ASTGNN, MSpace, and DiskNet. The NCF curve is flat and lowest, at about 2.3. DiskNet lies between about 29 and 31, MSpace is flat near 33, D2STGNN rises from about 42 to about 51, and ASTGNN rises from about 19 to about 47.}
  \end{minipage}
  \hfill
  \begin{minipage}[t]{0.45\textwidth}
    \centering
    \includegraphics[width=\linewidth]{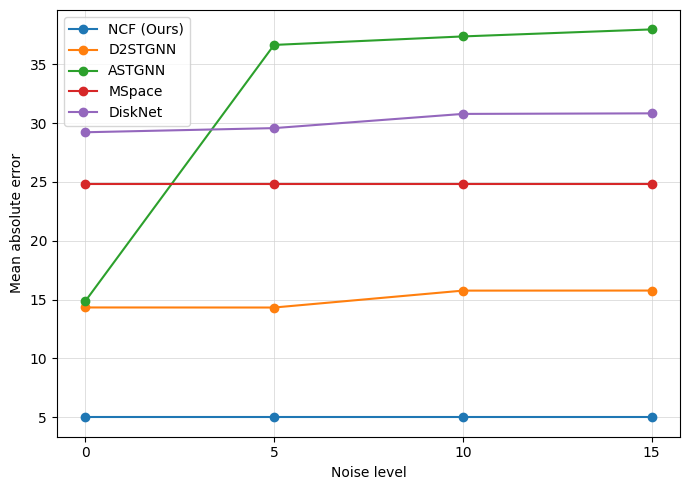}
    \caption{Test error evolution on PEMS08, with 30\% of the test data corrupted by discrete noise.}
    \label{fig:p6}
    \alttext{Line plot of mean absolute error against noise level (0, 5, 10, and 15) for NCF, D2STGNN, ASTGNN, MSpace, and DiskNet. The NCF curve is flat and lowest, at about 5. D2STGNN lies between about 14 and 16, MSpace is flat near 25, DiskNet lies between about 29 and 31, and ASTGNN rises from about 15 to about 38.}
  \end{minipage}
\end{figure}

All reported test errors are mean absolute errors (MAEs). We train the competing methods with the hyper-parameters proposed by their respective authors, but truncate training to a computational time similar to that of NCF for a fair comparison. This choice is motivated by our goal of designing computationally efficient forecasting methods under limited resources. We assess the robustness of the different methods under discrete i.i.d.\ perturbations---specifically, Bernoulli noise matrices---in challenging settings with high noise levels. Additional experiments are reported in Appendix~\ref{app-A}, together with a comparison of training times.

Figures~\ref{fig:p3}, \ref{fig:p5}, and~\ref{fig:p6} show that NCF significantly outperforms the competing methods. This is partly due to the highly noisy nature of the dataset, illustrated in Figure~\ref{fig:p4}, which is representative of many real-world settings. Notably, NCF outperforms state-of-the-art competitors even in the absence of topology noise (noise level 0 in Figures~\ref{fig:p3}, \ref{fig:p5}, and~\ref{fig:p6}). Across models, datasets, and perturbations, performance stabilizes above a certain noise level: once the network structure is destroyed, the forecasting schemes no longer exploit the topology information. We further evaluate NCF under correlated noise in Appendix~\ref{correlated}.

% =====================================================================
\section{Limitations and outlook} \label{sec:limitations}
% =====================================================================

While NCF performs competitively, it has limitations that we aim to address in future research. First, it relies on a two-stage training procedure rather than an end-to-end formulation. Moreover, since its model reduction component is probabilistic, other approaches may perform better when system trajectories are known exactly.

\begin{figure}[ht]
  \centering
  \begin{minipage}[t]{0.45\textwidth}
    \centering
    \includegraphics[width=\linewidth]{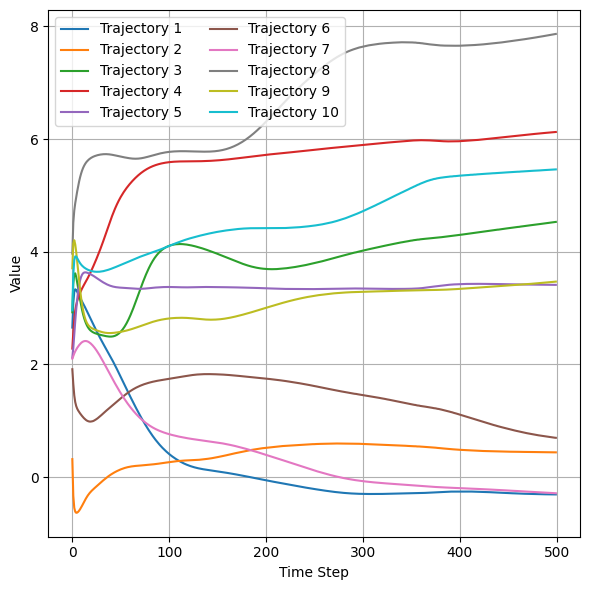}
    \caption{Noise-free state trajectories of the Kuramoto model.}
    \label{fig:500}
    \alttext{Line plot of ten smooth Kuramoto trajectories over 500 time steps, with values between about -1 and 8.}
  \end{minipage}
  \hfill
  \begin{minipage}[t]{0.45\textwidth}
    \centering
    \includegraphics[width=\linewidth]{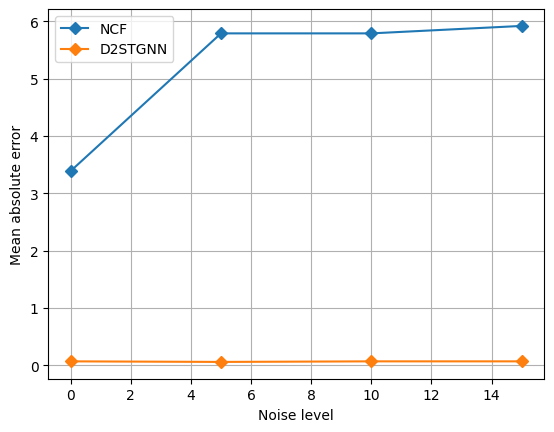}
    \caption{Test error evolution for a Kuramoto network of size $n=500$, with 30\% of the test data corrupted by discrete noise.}
    \label{fig:1000}
    \alttext{Line plot of mean absolute error against noise level from 0 to 15 for NCF and D2STGNN. The NCF error rises from about 3.4 to about 5.9, whereas the D2STGNN error stays close to 0.}
  \end{minipage}
\end{figure}

We investigate this aspect by testing the forecasting methods on a synthetic dataset based on the Kuramoto system of ODEs, which is widely used across the biological, chemical, and electrical domains to simulate systems such as circadian oscillators, cardiac pacemaker cells, and electrical power networks \citep{discacciati2021modeling, dorfler2014synchronization}. For the topology, we generate an Erd\H{o}s--R\'enyi random graph with connection probability $0.3$. We report results for a network of size $n=500$ in Figure~\ref{fig:1000}.

NCF under-performs on smooth, uncertainty-free trajectories such as those illustrated in Figure~\ref{fig:500}. This behaviour stems from the probabilistic nature of NCF, whose randomized selection of the reduced model introduces a degree of non-smoothness, although this same randomization enables scalability. Consequently, when trained on clean data such as the smooth solutions of a Kuramoto system, NCF does not perform as well as randomization-free approaches like D2STGNN. This contrasts with the results obtained on real-world trajectories in the previous section, but is not unexpected, as learning methods are generally subject to an accuracy--robustness trade-off \citep{owhadi2015brittleness, dakhmouche2026noise}.

% =====================================================================
\section{Conclusion} \label{conclusion}
% =====================================================================

In this work, we addressed the open problem of forecasting network dynamical systems under uncertainty in their underlying topology. We characterized the sensitivity of network trajectories to random perturbations, identifying noise regimes that delineate when reliable prediction is feasible and when it necessarily breaks down. On the algorithmic side, we developed a Bayesian coreset formulation of network forecasting that yields a low-dimensional representation of network dynamics. Combined with GCN embeddings and RNN temporal modelling, this approach provides a robust and scalable forecasting scheme.

Our results integrate theoretical analysis and probabilistic model reduction: the former clarifies the fundamental limits of predictability, while the latter delivers a practical and affordable method for achieving it. Evaluation on real-world datasets confirms that the proposed approach outperforms state-of-the-art baselines in noisy settings. By combining noise-regime analysis with Bayesian coreset-based reduction, we provide a methodology that can be extended to more complex settings involving structured or correlated perturbations, with direct impact on domains such as epidemiology, transportation, and power systems, where topology uncertainty is inherent.

% =====================================================================
\section*{Data availability}
% =====================================================================

An implementation of the proposed method is available at \url{https://zenodo.org/records/15496365}. The PEMS traffic datasets analysed in this study are publicly available from \citet{guo2021learning}, and the Barab\'asi--Albert and social web network datasets from \citet{li2024predicting}. The publicly available code of \citet{guo2021learning} and \citet{shao2022decoupled} is used for the baselines.

% =====================================================================
\section*{Funding}
% =====================================================================

This work was supported by the Swiss National Science Foundation [grant number 212876].

% =====================================================================
\section*{Acknowledgements}
% =====================================================================

We acknowledge computational resources from the Swiss National Supercomputing Centre (CSCS).

% =====================================================================
% Appendices (placed before the references, as required by the journal)
% =====================================================================
\appendix

\section{Experimental setup and additional numerical results} \label{app-A}

\subsection{Experimental setup}

We train the competing methods with the hyper-parameters optimized by their respective authors \citep{shao2022decoupled, guo2021learning, li2024predicting, rahmannode}.

\begin{table}[ht]
\centering
\caption{Training time of each forecasting method on PEMS03, for the number of epochs suggested by the respective authors.}
\label{time}
\small
\setlength{\tabcolsep}{2.5pt}
\begin{tabular}{lccccc}
\toprule
 & NCF & ASTGNN & D2STGNN & DiskNet & mspace \\
\midrule
Time (h) & 3.41 & 19.57 & 6.83 & 3.96 & 0.16 \\
\bottomrule
\end{tabular}
\end{table}

Table~\ref{time} compares training times. The significant gain over deep learning competitors stems notably from the fact that NCF performs the time evolution in a much smaller space. The \texttt{mspace} method is not deep learning based and hence has a very short execution time.

% AI disclosure (journal: Methods or Acknowledgements, and also the cover letter)
During the preparation of this work, the authors used generative artificial intelligence (AI) tools, namely AI agents and large language model assistants, to support the implementation of the numerical experiments and to help with the writing and formatting of the manuscript. The authors reviewed and edited all AI-assisted output and take full responsibility for the content of the publication. No AI tool is listed as an author.

\subsection{Error bars and additional dataset}

\begin{figure}[ht]
  \centering
  \begin{minipage}[t]{0.45\textwidth}
    \centering
    \includegraphics[width=\linewidth]{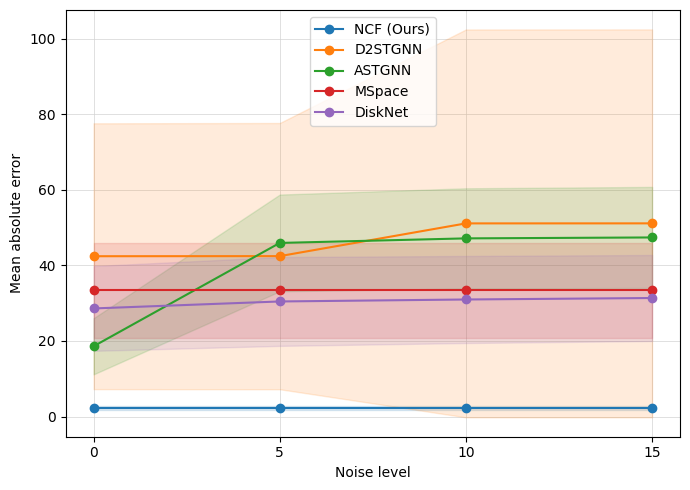}
    \caption{Test error evolution on PEMS04, 30\% corrupted test data with discrete noise, $2\sigma$ error bars.}
    \label{fig:bar-pems4}
    \alttext{Line plot of mean absolute error against noise level (0 to 15) with shaded error bands for NCF, D2STGNN, ASTGNN, MSpace, and DiskNet. The NCF curve is flat near 2 with a narrow band; the other methods lie between about 19 and 51 with much wider bands.}
  \end{minipage}
  \hfill
  \begin{minipage}[t]{0.45\textwidth}
    \centering
    \includegraphics[width=\linewidth]{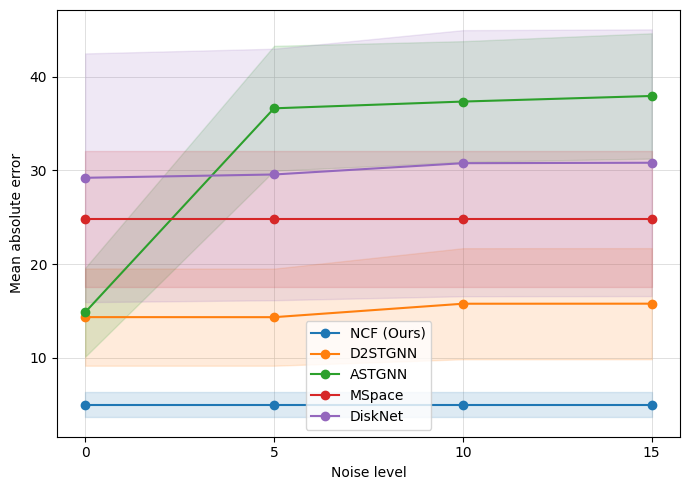}
    \caption{Test error evolution on PEMS08, 30\% corrupted test data with discrete noise, $2\sigma$ error bars.}
    \label{fig:bar-pems8}
    \alttext{Line plot of mean absolute error against noise level (0 to 15) with shaded error bands for NCF, D2STGNN, ASTGNN, MSpace, and DiskNet. The NCF curve is flat near 5 with a narrow band; the other methods lie between about 14 and 38 with wider bands.}
  \end{minipage}
\end{figure}

\begin{figure}[ht]
  \centering
  \begin{minipage}[t]{0.45\textwidth}
    \centering
    \includegraphics[width=\linewidth]{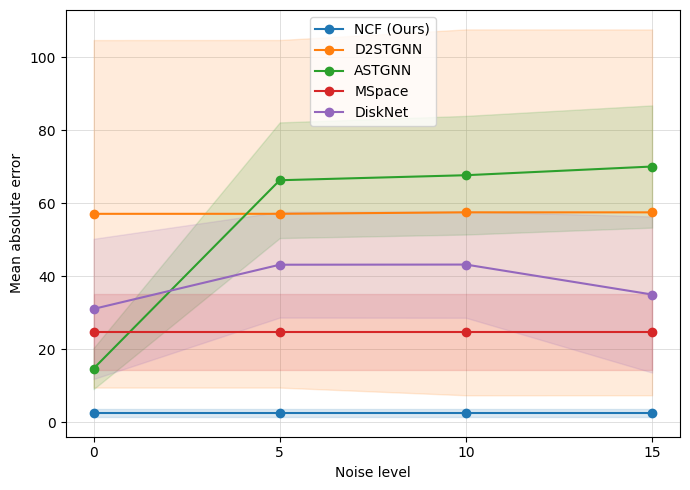}
    \caption{Test error evolution on PEMS03, 30\% corrupted test data with discrete noise, $2\sigma$ error bars.}
    \label{fig:bar-pems3}
    \alttext{Line plot of mean absolute error against noise level (0 to 15) with shaded error bands for NCF, D2STGNN, ASTGNN, MSpace, and DiskNet. The NCF curve is flat near 2.5 with a narrow band; the other methods lie between about 15 and 70 with much wider bands.}
  \end{minipage}
  \hfill
  \begin{minipage}[t]{0.45\textwidth}
    \centering
    \includegraphics[width=\linewidth]{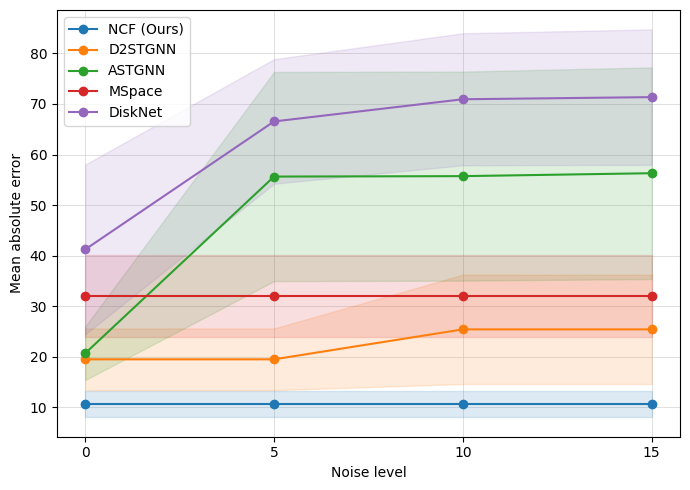}
    \caption{Test error evolution on PEMS07, 30\% corrupted test data with discrete noise, $2\sigma$ error bars.}
    \label{fig:bar-pems7}
    \alttext{Line plot of mean absolute error against noise level (0 to 15) with shaded error bands for NCF, D2STGNN, ASTGNN, MSpace, and DiskNet. The NCF curve is flat near 11 with a narrow band; the other methods lie between about 20 and 71 with wider bands.}
  \end{minipage}
\end{figure}

We report additional results on the PEMS07 dataset of \citet{guo2021learning}, alongside PEMS03, PEMS04, and PEMS08 considered in Section~\ref{sec:numerics-results}, together with error bars, in Figures~\ref{fig:bar-pems4}--\ref{fig:bar-pems7}. The competing methods incur a higher error once the topology is perturbed, but beyond a certain level the effect of the perturbation becomes negligible. This can be explained by the fact that, beyond a certain noise level, the graph information is completely destroyed; it also suggests that the static graph information could be leveraged more effectively. Overall, given the inherent noise in real-world time series, NCF, which is designed to be robust, performs considerably better.

\subsection{Bayesian coreset ablation and sensitivity}

We explore the sensitivity of the proposed method to the size $m$ of the reduced space obtained via Bayesian coresets (Tables~\ref{tab:k_ablation} and~\ref{tab:k_ablation_2}). The method is robust to the coreset size, which confirms a further computational advantage: no extensive coreset size optimization is required to reach good performance.

\begin{table}[ht]
\centering
\caption{Effect of the coreset size $m$ on loss and wall time for PEMS03.}
\label{tab:k_ablation}
\small
\setlength{\tabcolsep}{4pt}
\begin{tabular}{lcccc}
\toprule
$m$ & 10 & 20 & 40 & 80 \\
\midrule
MAE & $2.686 \pm 1.367$ & $3.772 \pm 2.065$ & $3.699 \pm 1.833$ & $3.339 \pm 1.799$ \\
Wall time (s) & 8663 & 8335 & 7974 & 7899 \\
\bottomrule
\end{tabular}
\end{table}

\begin{table}[ht]
\centering
\caption{Effect of the coreset size $m$ on loss and wall time for PEMS04.}
\label{tab:k_ablation_2}
\small
\setlength{\tabcolsep}{4pt}
\begin{tabular}{lcccc}
\toprule
$m$ & 10 & 20 & 40 & 80 \\
\midrule
MAE & $2.565 \pm 1.131$ & $2.681 \pm 0.858$ & $2.973 \pm 1.515$ & $2.747 \pm 1.305$ \\
Wall time (s) & 2291 & 2547 & 4627 & 4667 \\
\bottomrule
\end{tabular}
\end{table}

Furthermore, Table~\ref{tab:mae_noise0} compares Bayesian and uniform coresets on different datasets. As expected, the Bayesian version improves performance, as it provides a form of inductive bias.

\begin{table}[ht]
\centering
\caption{MAE comparison of Bayesian versus uniform coreset reduction.}
\label{tab:mae_noise0}
\begin{tabular}{lccc}
\toprule
\textbf{Model} & \textbf{PEMS03} & \textbf{PEMS04} & \textbf{PEMS08} \\
\midrule
Bayesian & $2.49 \pm 1.15$ & $2.28 \pm 0.63$ & $4.99 \pm 2.43$ \\
Uniform  & $5.14 \pm 2.22$ & $4.96 \pm 4.80$ & $3.79 \pm 0.09$ \\
\bottomrule
\end{tabular}
\end{table}

\section{Beyond i.i.d.\ noise} \label{correlated}

\begin{figure}[ht]
  \centering
  \begin{minipage}[t]{0.45\textwidth}
    \centering
    \includegraphics[width=0.9\linewidth]{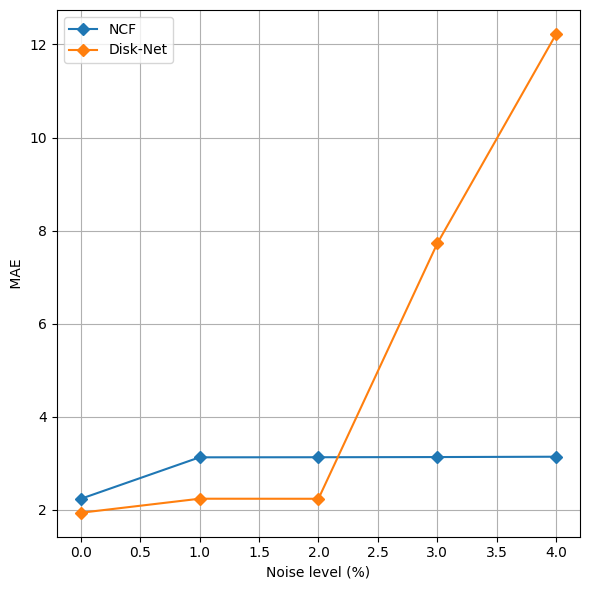}
    \caption{Test error evolution on the social web dataset, 10\% corrupted test data with discrete noise.}
    \label{fig:web1}
    \alttext{Line plot of mean absolute error against noise level from 0 to 4 per cent for NCF and DiskNet. The NCF error rises from about 2.2 to about 3.1 and then stays flat. The DiskNet error stays near 2 up to a noise level of 2 per cent and then rises to about 12.}
  \end{minipage}
  \hfill
  \begin{minipage}[t]{0.45\textwidth}
    \centering
    \includegraphics[width=0.9\linewidth]{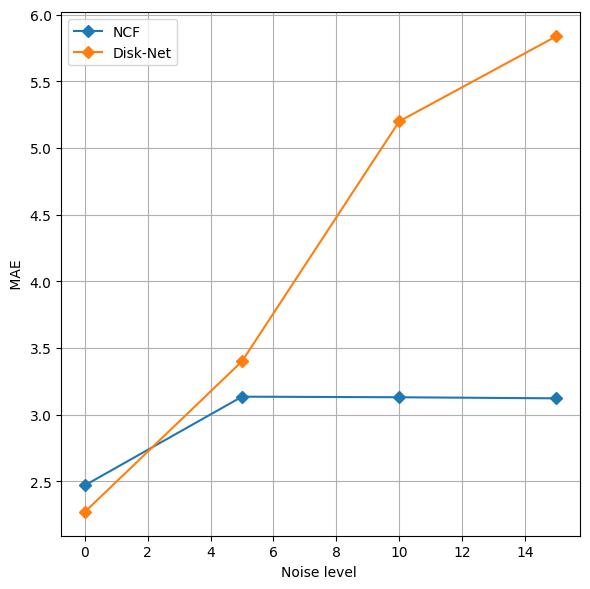}
    \caption{Test error evolution on the Barab\'asi--Albert dataset, 10\% corrupted test data with discrete noise.}
    \label{fig:BA1}
    \alttext{Line plot of mean absolute error against noise level from 0 to 15 for NCF and DiskNet. The NCF error rises from about 2.5 to about 3.1 and then stays flat. The DiskNet error rises steadily from about 2.3 to about 5.8.}
  \end{minipage}
\end{figure}

We further evaluate NCF under high-dimensional correlated noise on the Barab\'asi--Albert and social web networks of \citet{li2024predicting}, comparing against the most recent state-of-the-art approach, DiskNet, on the datasets introduced by its authors. Results are reported in Figures~\ref{fig:web1} and~\ref{fig:BA1}, with additional noise in the node values. NCF outperforms DiskNet as soon as there is noise in the topology, maintaining stable performance under correlated noise.

\section{Code and pseudo-code} \label{app:algo}

An implementation of the proposed method is available at \url{https://zenodo.org/records/15496365} (see also the Data availability statement). Pseudo-code is given in Algorithm~\ref{alg:coreset_gnn_rnn_training}.

\begin{algorithm}[ht]
\caption{Bayesian Coreset Forecasting with GNN-RNN and Encoder-Decoder Training}
\label{alg:coreset_gnn_rnn_training}
\begin{algorithmic}[1]
\Require Node state time series $\{x_1^t, \dots, x_n^t\}_{t=1}^T$, adjacency matrix $A = (a_{ij})_{i,j=1}^n$, GNN encoder $f_{\mathrm{GNN}}$, GNN decoder $g_{\mathrm{GNN}}$, RNN model $f_{\mathrm{RNN}}$, Bayesian coreset selector $\mathcal{C}$, forecasting horizon $H$
\Ensure Forecasted node states $\{\hat{x}_i^{T+h}\}_{i=1}^n$ for $h=1,\dots,H$

\Statex \textit{--- Encoder-decoder training with coreset reduction ---}
\For{each training iteration}
    \For{$t = 1$ to $T$}
        \State $H^t \gets f_{\mathrm{GNN}}(A, \{x_i^t\}_{i=1}^n)$ \Comment{Encode full graph embeddings}
        \State $\widetilde{H}^t \gets \mathcal{C}(H^t)$ \Comment{Select coreset embeddings}
        \State $\hat{H}^t \gets g_{\mathrm{GNN}}(A, \widetilde{H}^t)$ \Comment{Decode back to full embedding}
    \EndFor
    \State $\mathcal{L}_{\mathrm{rec}} \gets \sum_{t=1}^T \| H^t - \hat{H}^t \|^2$ \Comment{Reconstruction loss}
    \State Update parameters of $f_{\mathrm{GNN}}$ and $g_{\mathrm{GNN}}$ by backpropagation on $\mathcal{L}_{\mathrm{rec}}$
\EndFor

\Statex \textit{--- Forecasting with trained encoder-decoder and RNN ---}
\For{$t = 1$ to $T$}
    \State $H^t \gets f_{\mathrm{GNN}}(A, \{x_i^t\}_{i=1}^n)$ \Comment{Embed node features with GNN}
    \State $\widetilde{H}^t \gets \mathcal{C}(H^t)$ \Comment{Select Bayesian coreset embeddings}
\EndFor
\State Initialize RNN hidden state $h^0$
\For{$t = 1$ to $T$}
    \State $h^t \gets f_{\mathrm{RNN}}(\widetilde{H}^t, h^{t-1})$ \Comment{Evolve embeddings over time}
\EndFor
\For{$h = 1$ to $H$}
    \State $h^{T+h} \gets f_{\mathrm{RNN}}(\texttt{NULL}, h^{T+h-1})$ \Comment{Rollout without new input}
    \State $\widetilde{H}^{T+h} \gets \mathrm{Decoder}(h^{T+h})$ \Comment{Decode reduced embedding}
    \State $\{\hat{x}_i^{T+h}\}_{i=1}^n \gets g_{\mathrm{GNN}}(A, \widetilde{H}^{T+h})$ \Comment{GNN decode to full node states}
\EndFor
\State \Return $\{\hat{x}_i^{T+h}\}_{i=1}^n$ for $h=1,\dots,H$
\end{algorithmic}
\end{algorithm}

% =====================================================================
% References: numbered in order of first citation, Oxford SciMed style
% (source data in references.bib, which is not read at compile time)
% =====================================================================

\end{document}